\documentclass[journal]{IEEEtran}
\usepackage{amsmath,amssymb}
\usepackage[T1]{fontenc}
\usepackage{graphicx}
\usepackage{array,booktabs}
\usepackage{url}
\usepackage{textcomp}
\usepackage[hidelinks]{hyperref}

\renewcommand{\thetable}{\arabic{table}}
\usepackage{newunicodechar}
\newunicodechar{×}{\ensuremath{\times}}
\newunicodechar{−}{\ensuremath{-}}
\newunicodechar{°}{\textdegree}
\newunicodechar{≈}{\ensuremath{\approx}}
\begin{document}
\hypersetup{pdftitle={Resource Adequacy with Renewables and Storage—Part IV: Storage Fleets, Coupled Reservoirs, and Fuel Security},pdfauthor={Philip Q. Hanser},pdfkeywords={resource adequacy, energy storage, capacity accreditation}}
\title{Resource Adequacy with Renewables and Storage---Part IV: Storage Fleets, Coupled Reservoirs, and Fuel Security}
\author{Philip~Q.~Hanser,~\IEEEmembership{Life~Member,~IEEE}\thanks{P.~Q. Hanser is a Principal Emeritus of The Brattle Group, Boston, MA 02108 USA (e-mail: Philip.Hanser@affiliate.brattle.com). The views expressed are the author's own and do not represent the positions of The Brattle Group or of any client.}}
\maketitle
\begin{abstract}
This paper extends the single-reservoir analysis of Parts I to III of this study to storage fleets and coupled reservoirs. Those Parts decompose expected energy not served exactly into a power-limited term and an energy-limited boundary term, and price storage power and storage energy separately. The joint state of charge of a storage fleet is a reflected process in a box, the product of the units' ranges, with one boundary term for each unit's empty face. On 76 years of Spanish weather, a fleet behaves as a single reservoir with its total power and energy only when dispatch levels the units' remaining hours and the fleet's sustained-power envelope matches that of the single reservoir. Single-reservoir prices overstate the class ratings of added units by 21\% to 77\%. Reservoirs coupled across years or through the weather need more energy than single-reservoir conventions assume. In a low-thermal system with hydrogen-like storage, the convention of starting each year full understates the energy needed by 27\%. In New England with electrified heating, a fuel inventory drained by the same cold spells as the battery multiplies the added firm capacity needed by up to 10, and roughly doubles the inventory needed to remove the shortfall, compared with a fuel limit independent of the weather.
\end{abstract}

\begin{IEEEkeywords}
Capacity accreditation, energy storage, fuel security, power system reliability, renewable energy sources, stochastic processes
\end{IEEEkeywords}

\emph{This paper is Part IV of a four-part study. Parts I {[}1{]}, II {[}2{]}, and III {[}3{]} are cited in the form {[}1, Sec. 8.7{]};
unqualified section numbers refer to this paper.}

\hypertarget{introduction}{%
\section*{1. Introduction}}

Parts I--III treat storage as one reservoir. Part I {[}1{]} shows that
for a single reservoir under reliability-greedy dispatch, expected
energy not served (EENS) splits exactly into a power-limited term and
the expected regulator of the state of charge at its empty boundary, the
boundary term; Part II {[}2{]} measures the split on 4 years of Spanish
data; and Part III {[}3{]} extends the record to 1950--2025 and derives
separate marginal values, the power credit and the energy credit, that
together give the capacity credit of any addition.

In practice, storage is a fleet of units
with different ratings; seasonal storage carries energy from one year
into the next; and fuel inventories deplete in the same cold spells that
drain batteries {[}1, footnote 8{]}. Each case couples several
reservoirs. Single-reservoir results survive for a fleet only under conditions on dispatch
and on the fleet's sustained-power envelope (Section 3). For reservoirs
coupled across years or through the weather they do not: the
season-entry state and the common driver both raise the energy a system
needs (Sections 4 and 5). Section 2 sets out the system; Section 6 draws
the implications; Appendix A gives the derivations.

\hypertarget{system-and-calibration}{%
\section*{2. System and calibration}}

The system is that of Part III: Spanish weather for 1950--2025 in 2,550
paired years, each of the seventy-five renewable winters of the
reanalysis record {[}4{]}, {[}5{]} matched with each of the thirty-four
demand winters of the Pan-European Climatic Database {[}6{]}; mean load
28.7 GW; wind and solar providing 90\% of load energy; and twenty-six
thermal units of 1 GW with a 6\% forced-outage rate and 48-hour mean
repair time. Firm capacity, capacity available in every hour, is added
until the system meets a loss-of-load expectation (LOLE) of 0.1 day per
year; with a single 12-GW, 12-hour reservoir it is 2.49 GW. Credits
follow {[}3, Sec. 5{]}: the power credit is the firm capacity that one
more gigawatt of storage power is worth with energy fixed, the energy
credit the firm capacity that one more gigawatt-hour is worth with power
fixed. Section 4 uses the chronological Spanish run of {[}3, Sec.
2.2{]}, and Section 5 the New England system of {[}3, Sec. 6{]}, built
from the Pacific Northwest National Laboratory energy-drought data
{[}7{]} with electrified heating and offshore wind.

\hypertarget{a-fleet-reduces-to-one-reservoir-only-under-good-dispatch-and-a-matching-envelope}{%
\section*{3. A fleet reduces to one reservoir only under leveling dispatch
and a matching
envelope}\label{a-fleet-reduces-to-one-reservoir-only-under-good-dispatch-and-a-matching-envelope}}

\hypertarget{the-fleet-is-a-reflected-process-in-a-box}{%
\subsection*{3.1 The fleet is a reflected process in a
box}\label{the-fleet-is-a-reflected-process-in-a-box}}

With \(n\) units, the state of charge is a vector held in the box
\(\prod_i[0,\bar E_i]\), and the reflection at each unit's empty and
full faces is a multidimensional Skorokhod problem {[}8{]}. The
decomposition of {[}1, Sec. 8.3{]} survives with one regulator per empty
face: unserved energy is the power-limited term, with the fleet's
available power, plus the regulators at the faces on which a unit is
empty while the deficit exceeds what the other units can provide. The
dispatch rule sets the direction of reflection when a unit reaches a
face, so a fleet's totals do not determine its performance. Its \emph{envelope}, the
power it can sustain at constant output for \(t\) hours, satisfies

\[\Pi(t)=\sum_{i}\min\!\left(P_i,\ \frac{\bar E_i}{t}\right)\ \le\ \min\!\left(\sum_i P_i,\ \frac{\sum_i \bar E_i}{t}\right)\]

(Appendix A.1): a single reservoir with the fleet's totals has the
highest envelope those totals allow, and any mix of durations falls
below it between the shortest and longest unit durations.

Three fleets share the totals of a 12-GW, 12-hour reservoir (144 GWh):
fleet A with 4 GW each of 4-, 8-, and 24-hour units; fleet B with 6 GW
each of 2- and 22-hour units; and fleet C with 8 GW of 6-hour and 4 GW
of 24-hour units. Five dispatch rules are compared. \emph{Level
time-to-go} {[}9{]} discharges from the units with the most hours left
at full power, bringing them to a common level, and charges the units
with the fewest hours left first. Two fixed orders discharge the longest
or the shortest units first; a mixed rule uses time-to-go for discharge
and proportional charging; and \emph{proportional} dispatch draws every
unit at the same share of its power rating.

\hypertarget{dispatch-matters-more-than-composition}{%
\subsection*{3.2 Dispatch matters more than
composition}\label{dispatch-matters-more-than-composition}}

\begin{table}[!t]
\caption{EENS of each fleet relative to the single 12-GW, 12-hour reservoir}
\centering\footnotesize
\begin{tabular}{@{}>{\raggedright\arraybackslash}p{\dimexpr 0.340\columnwidth-2\tabcolsep\relax}>{\raggedleft\arraybackslash}p{\dimexpr 0.220\columnwidth-2\tabcolsep\relax}>{\raggedleft\arraybackslash}p{\dimexpr 0.220\columnwidth-2\tabcolsep\relax}>{\raggedleft\arraybackslash}p{\dimexpr 0.220\columnwidth-2\tabcolsep\relax}@{}}
\toprule
Dispatch rule & Fleet A & Fleet B & Fleet C \\
\midrule
Level time-to-go & 1.08 & 2.93 & 1.09 \\
Longest duration first & 1.10 & 2.93 & 1.09 \\
Time-to-go discharge, proportional charging & 1.15 & 3.02 & 1.14 \\
In proportion to power & 2.23 & 6.90 & 2.23 \\
Shortest duration first & 4.35 & 13.15 & 4.37 \\
\bottomrule
\end{tabular}
\par\smallskip\parbox{\columnwidth}{\footnotesize Paired years, one outage history each; single-reservoir EENS 0.884 GWh
per year. With ten histories per paired year, fleet A's ratio under
time-to-go is 1.14.}
\end{table}

Time-to-go leveling is the best rule for every fleet, and
longest-duration-first is nearly as good (Table 1). Both keep the short
units in reserve for the hours of highest deficit, when their power is
needed. Proportional dispatch drains the short units in every small
deficit and doubles EENS; shortest-first more than quadruples it. Under
time-to-go or longest-first dispatch, fleets A and C stay within 8\% to 14\% of the single
reservoir.

\hypertarget{the-envelope-decides-when-one-reservoir-suffices}{%
\subsection*{3.3 The envelope decides when one reservoir
suffices}\label{the-envelope-decides-when-one-reservoir-suffices}}

\begin{table*}[!t]
\caption{Envelope, EENS, effective energy, and average credits (time-to-go
dispatch)}
\centering\footnotesize
\begin{tabular}{@{}>{\raggedright\arraybackslash}p{\dimexpr 0.240\textwidth-2\tabcolsep\relax}>{\raggedleft\arraybackslash}p{\dimexpr 0.109\textwidth-2\tabcolsep\relax}>{\raggedleft\arraybackslash}p{\dimexpr 0.109\textwidth-2\tabcolsep\relax}>{\raggedleft\arraybackslash}p{\dimexpr 0.109\textwidth-2\tabcolsep\relax}>{\raggedleft\arraybackslash}p{\dimexpr 0.109\textwidth-2\tabcolsep\relax}>{\raggedleft\arraybackslash}p{\dimexpr 0.109\textwidth-2\tabcolsep\relax}>{\raggedleft\arraybackslash}p{\dimexpr 0.109\textwidth-2\tabcolsep\relax}>{\raggedleft\arraybackslash}p{\dimexpr 0.109\textwidth-2\tabcolsep\relax}@{}}
\toprule
Fleet & Power for 4 h (GW) & Power for 8 h (GW) & Power for 16 h (GW) & EENS (GWh/yr) & Effective energy (GWh) & Average credit, EENS & Average credit, LOLE \\
\midrule
Single, 12 GW × 12 h & 12.0 & 12.0 & 9.0 & 0.884 & 144 & 0.86 & 0.98 \\
A: 4 GW × 4, 8, and 24 h & 12.0 & 10.0 & 7.0 & 0.957 & 139 & 0.86 & 0.98 \\
B: 6 GW × 2 and 22 h & 9.0 & 7.5 & 6.8 & 2.588 & 90 & 0.75 & 0.85 \\
C: 8 GW × 6 h, 4 GW × 24 h & 12.0 & 10.0 & 7.0 & 0.960 & 139 & 0.86 & 0.98 \\
\bottomrule
\end{tabular}
\par\smallskip\parbox{\textwidth}{\footnotesize Effective energy: energy of a single 12-GW reservoir with the same EENS.
Average credit: firm capacity per GW of storage power that replaces the
whole fleet at equal EENS or equal LOLE, as in {[}2, Sec. 3{]}.}
\end{table*}

Fleets A and C differ in composition but their envelopes differ only
between 4 and 8 hours, and their EENS by 0.3\% (Table 2, Fig. 1). Fleet B sustains 9 GW for 4 hours and 7.5 GW for 8 hours, against 12 GW for the
single reservoir; its EENS is 2.9 times the single reservoir's, it
behaves as a single reservoir with 90 GWh rather than 144, and its
average credit falls from 0.86 to 0.75 GW per GW. A fleet can therefore
be represented by its envelope at the durations of the shortfalls it
must cover, here roughly 4 to 16 hours, rather than by its totals.

\begin{figure*}[!t]
\centering
\includegraphics[width=\textwidth]{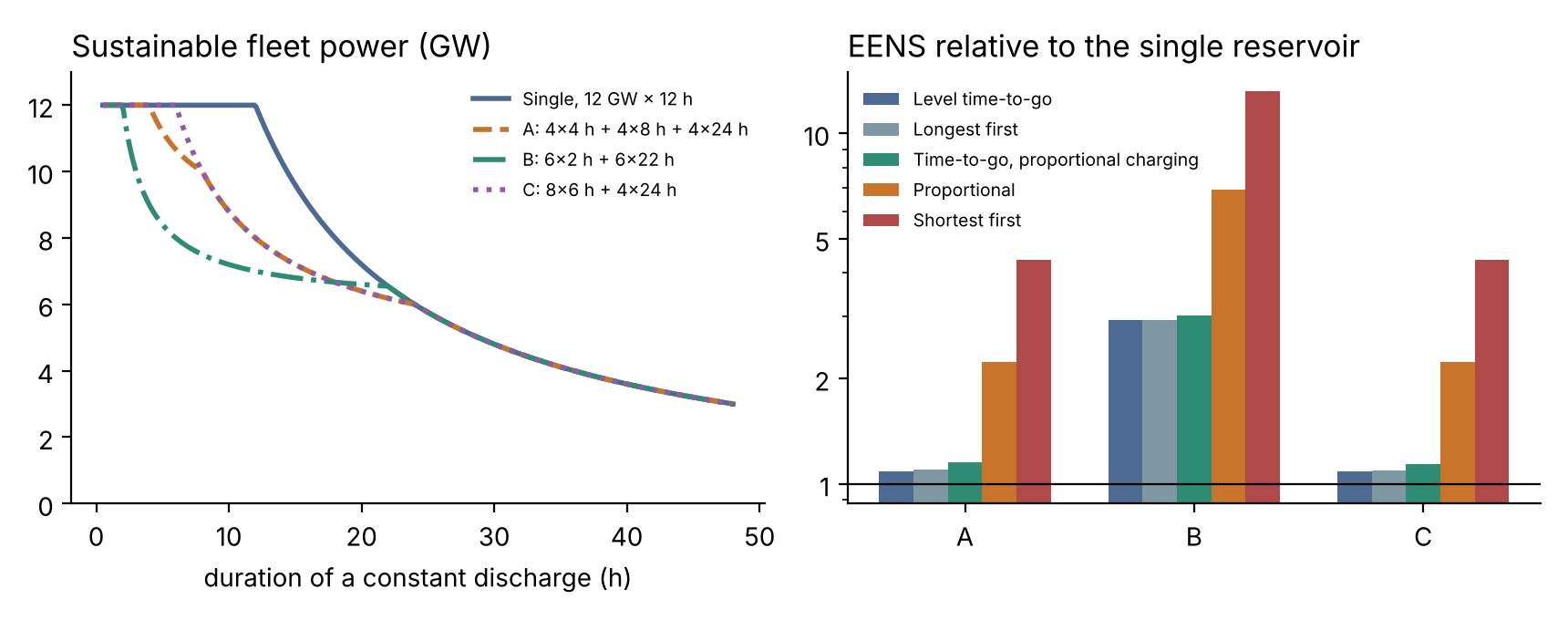}
\caption{Power each fleet can sustain at constant output (left); EENS relative to
the single reservoir by dispatch rule (right, logarithmic scale).}
\end{figure*}

\hypertarget{unit-credits-ratings-for-additions-and-average-credits-answer-different-questions}{%
\subsection*{3.4 Unit credits, ratings for additions, and average credits
answer different
questions}\label{unit-credits-ratings-for-additions-and-average-credits-answer-different-questions}}

\begin{table*}[!t]
\caption{Marginal credits of the units in fleet A, and capacity credit of a new
1-GW unit (time-to-go dispatch)}
\centering\footnotesize
\begin{tabular}{@{}>{\raggedright\arraybackslash}p{\dimexpr 0.240\textwidth-2\tabcolsep\relax}>{\raggedleft\arraybackslash}p{\dimexpr 0.190\textwidth-2\tabcolsep\relax}>{\raggedleft\arraybackslash}p{\dimexpr 0.190\textwidth-2\tabcolsep\relax}>{\raggedleft\arraybackslash}p{\dimexpr 0.190\textwidth-2\tabcolsep\relax}>{\raggedleft\arraybackslash}p{\dimexpr 0.190\textwidth-2\tabcolsep\relax}@{}}
\toprule
Unit or addition & Power credit (GW/GW) & Energy credit (GW/GWh) & Capacity credit per GW & Two-price formula, single-reservoir prices \\
\midrule
4 GW × 4 h unit & 0.123 & 0.0279 & 0.235 & 0.240 \\
4 GW × 8 h unit & 0.151 & 0.0215 & 0.323 & 0.297 \\
4 GW × 24 h unit & 0.332 & 0.0101 & 0.575 & 0.523 \\
New 1-GW, 2-h unit &  &  & 0.119 & 0.211 \\
New 1-GW, 4-h unit &  &  & 0.169 & 0.240 \\
New 1-GW, 8-h unit &  &  & 0.239 & 0.297 \\
New 1-GW, 16-h unit &  &  & 0.339 & 0.410 \\
\bottomrule
\end{tabular}
\par\smallskip\parbox{\textwidth}{\footnotesize Central differences on 25,500 paired years. Single-reservoir prices on
the same sample: power 0.183 GW per GW, energy 0.0142 GW per GWh.}
\end{table*}

Inside fleet A, added power is worth 0.12 GW of firm capacity per GW in
the 4-hour unit and 0.33 in the 24-hour unit, which still holds energy
when the short units have emptied; added energy is worth 0.028 GW per
GWh in the 4-hour unit, whose energy runs out first, and 0.010 in the
24-hour unit (Table 3). The single-reservoir prices cannot reproduce
these values, but applied at each unit's own duration they give each
unit's capacity credit to within 10\%, because their errors offset there.

Class ratings of the kind PJM publishes are computed with the rest of
the fleet in place {[}10{]}. For fleet A, adding a 1-GW unit gives
ratings from 0.12 GW at 2 hours to 0.34 GW at 16 hours, and the
single-reservoir formula overstates them by 21\% to 77\%, most for the
shortest. A new unit enters a fleet whose envelope already lies below
the single reservoir's, so its power is backed by less fleet energy than
the single-reservoir prices assume. The average credit of Part II, 0.86
GW per GW at equal EENS, answers a different question: how much firm
capacity replaces the whole fleet. Along the path of building the
12-hour reservoir from zero, the marginal credit of a further 12-hour
gigawatt falls from 1.00 to about 0.32 at the full fleet, and averages
0.77; the remaining gap arises because firm capacity relieves fewer
hours in a system that already has storage. A class rating of about 0.3
and an average credit of 0.86 are consistent with the same reliability
model; one prices the next gigawatt and the other the whole fleet.

\hypertarget{seasonal-storage-the-season-entry-state-is-not-a-free-input}{%
\section*{4. Seasonal storage: the season-entry state is not a free
input}\label{seasonal-storage-the-season-entry-state-is-not-a-free-input}}

Every calculation in Parts II and III starts each July--June year with
the reservoir full. Part I notes that a seasonal system's forward
equations are seeded by the season-entry charge distribution {[}1, Sec.
7.5{]}. For a seasonal reservoir that state is an output of the previous
year, and the correct object is the periodic solution: an entry law
\(\mu\) that a year's random weather maps into itself. Setting \(\mu\)
to a point mass at full gives a lower bound on every additive metric,
because unserved energy is non-increasing in the initial state of charge
on every path (Appendix A.2).

In the Spanish system the bound is exact: 26 GW of
thermal capacity recharge a reservoir of 24 to 500 hours long before the
next July, and starting full each year and running the 75 years
continuously give the same EENS and LOLE. A system that relies on
storage for most of its firm supply is different. A low-thermal variant
keeps eight thermal units of 1 GW, scales renewables to 118\% of load
energy, and adds 41 GW of storage power, enough to cover the largest
deficit when renewable output is zero, at a round-trip efficiency of
0.4, roughly that of hydrogen, charged from renewable surplus only. On
the continuous chronological record, the energy that meets 0.1 day per
year is found under three conventions: full on each July 1; the 75 years
run continuously in their actual order; and ten random orders of the
years, which approximate the periodic solution with independent years.

\begin{table*}[!t]
\caption{Storage energy needed to meet 0.1 day per year, low-thermal system
(hours of 41-GW storage power)}
\centering\footnotesize
\begin{tabular}{@{}>{\raggedright\arraybackslash}p{\dimexpr 0.240\textwidth-2\tabcolsep\relax}>{\raggedleft\arraybackslash}p{\dimexpr 0.190\textwidth-2\tabcolsep\relax}>{\raggedleft\arraybackslash}p{\dimexpr 0.190\textwidth-2\tabcolsep\relax}>{\raggedleft\arraybackslash}p{\dimexpr 0.190\textwidth-2\tabcolsep\relax}>{\raggedleft\arraybackslash}p{\dimexpr 0.190\textwidth-2\tabcolsep\relax}@{}}
\toprule
Record and efficiency & Full each July 1 & Continuous, actual order & Continuous, random order & Understatement \\
\midrule
1950--2025, efficiency 0.4 & 283 (11.6 TWh) & 388 (15.9 TWh) & 399 (16.3 TWh) & 27\% (11\%--47\%) \\
1950--2025, efficiency 0.7 & 204 & 246 &  & 17\% \\
1950--2025, efficiency 1.0 & 172 & 195 &  & 12\% \\
1982--2016, efficiency 0.4 & 280 & 372 &  & 25\% \\
4-year windows of 1982--2013, efficiency 0.4 & 136--286 & 146--392 &  &  \\
\bottomrule
\end{tabular}
\par\smallskip\parbox{\textwidth}{\footnotesize Chronological record, 1982--2016 climate, twenty outage histories (sixty
give 283 and 390). Understatement: one minus the ratio of the first
column to the second; 95\% interval from a moving-block bootstrap of the
years with 5-year blocks.}
\end{table*}

Starting full each July understates the energy needed by 27\%, and the
understatement appears in all one hundred bootstrap resamples (Table 4).
At expected thermal availability the deepest drawdown of 1950--2025 runs
16 months, from May 1975 to September 1976, and reaches 415 hours of
storage power (17.0 TWh). The 1975/76 renewable year was the weakest on
record, at 87\% of mean output, and on July 1, 1976, the reservoir had
already lost 244 hours (Fig. 2); the full-entry convention cuts the
event in two at that date. Lower efficiency means slower refill and more
carry-over, so the understatement grows from 12\% at an efficiency of
1.0 to 27\% at 0.4.

\begin{figure*}[!t]
\centering
\includegraphics[width=\textwidth]{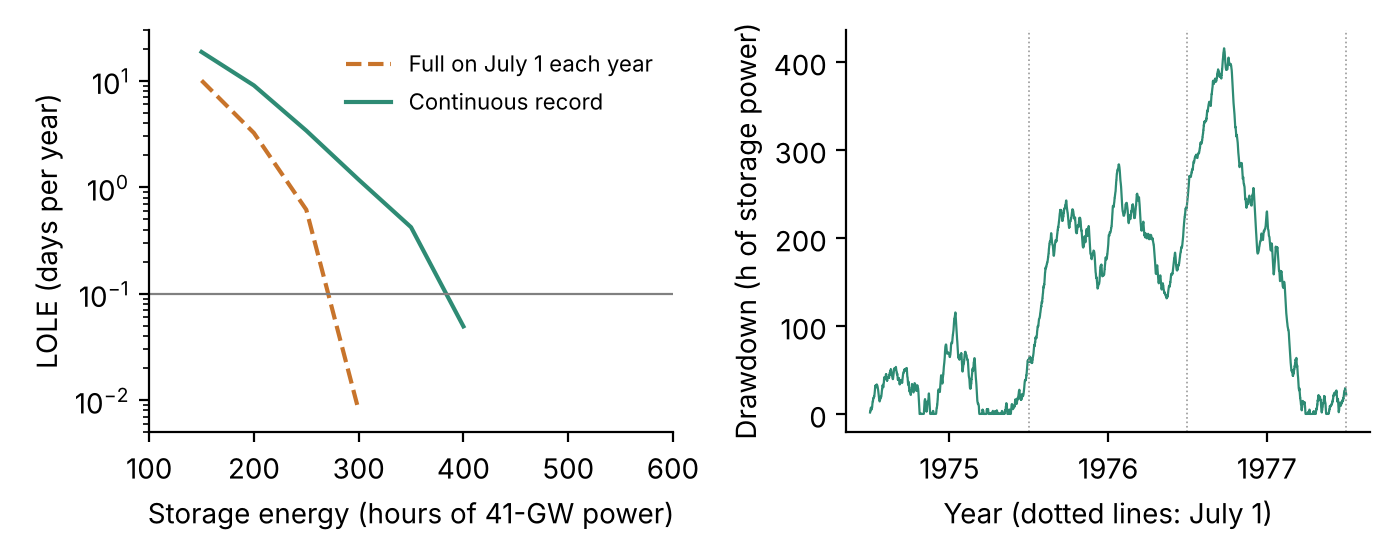}
\caption{Low-thermal system with seasonal storage: LOLE against storage energy
when the reservoir starts full each July 1 and when the record runs
continuously (left); drawdown of an unlimited reservoir at expected
thermal availability, July 1974--June 1977 (right).}
\end{figure*}

Persistence between years does not drive the result. Random orders of
the same years need slightly more energy than the actual order (399
against 388 hours), so the requirement comes from carry-over within a
run of two bad years, not from long memory in the weather, which agrees
with the low Hurst exponents of {[}3, Sec. 4{]} and with the finding of
Ruhnau and Qvist {[}11{]} that storage needs in Germany are set by rare
multi-week events and the energy carried into them. Record length
matters as it did for batteries: 4-year windows give requirements as low
as 146 hours.

\hypertarget{fuel-inventory-is-a-second-reservoir-drained-by-the-same-cold}{%
\section*{5. Fuel inventory is a second reservoir drained by the same
cold}\label{fuel-inventory-is-a-second-reservoir-drained-by-the-same-cold}}

Fuel inventory is an energy-limited reservoir, and in the cold tail the
event that draws down batteries also curtails gas deliverability {[}1,
footnote 8{]}. Appendix A.3 writes the pair as two nested reflected
processes: what the fuel reservoir fails to deliver passes into the
battery's deficit, and the decomposition of {[}1, Sec. 8.3{]} applies to
the battery with that driver.

The test case is the winter-peaking New England system with electrified
heating and offshore wind, on thirty-nine chronological winters with
fifty outage histories each. Thirteen of the twenty-six thermal units
burn pipeline gas, and the share of their capacity that pipeline gas can
provide falls linearly with daily population-weighted temperature, from
all of it at −5 °C to none at −15 °C. The rest must come from on-site
oil, an inventory measured in hours of the units' full output and
refilled at 5\% of the full burn rate. Oil is burned before the battery
discharges. This central limit binds about 400 hours a year and removes all pipeline gas for about 9 hours; a stricter limit (all gas above +2 °C,
none below −10 °C, refill at 2\%) binds about 1,760 hours a year and
removes all gas for about 90 hours. ISO New England's operational
fuel-security analysis treats the same exposure over a whole winter,
with oil inventories and their replenishment among the key variables
{[}12{]}. Firm capacity is calibrated to 0.1 day per year with unlimited
fuel (33\% of mean load for an 8-hour battery), and the firm capacity
that restores the standard is found for each inventory. The comparison
draws the gas limit from a different winter, so that the fuel constraint
is independent of the weather that drives the load and the battery.

\begin{table*}[!t]
\caption{Added firm capacity needed to restore 0.1 day per year when fuel is
limited (\% of mean load)}
\centering\footnotesize
\begin{tabular}{@{}>{\raggedright\arraybackslash}p{\dimexpr 0.240\textwidth-2\tabcolsep\relax}>{\raggedleft\arraybackslash}p{\dimexpr 0.190\textwidth-2\tabcolsep\relax}>{\raggedleft\arraybackslash}p{\dimexpr 0.190\textwidth-2\tabcolsep\relax}>{\raggedleft\arraybackslash}p{\dimexpr 0.190\textwidth-2\tabcolsep\relax}>{\raggedleft\arraybackslash}p{\dimexpr 0.190\textwidth-2\tabcolsep\relax}@{}}
\toprule
Gas limit & Battery (h) & Oil inventory (h of full output) & Same weather as load & Independent weather \\
\midrule
Central & 8 & 0 & 37.1 & 15.8 \\
Central & 8 & 12 & 8.4 & 1.3 \\
Central & 8 & 24 & 0.9 & 0 \\
Central & 8 & 48 & 0 & 0 \\
Central & 16 & 0 & 37.4 & 13.1 \\
Central & 16 & 12 & 5.7 & 0.6 \\
Stricter & 8 & 0 & 39.7 & 28.8 \\
Stricter & 8 & 24 & 17.7 & 7.6 \\
Stricter & 8 & 72 & 3.2 & 0 \\
Stricter & 8 & 168 & 0 & 0 \\
\bottomrule
\end{tabular}
\par\smallskip\parbox{\textwidth}{\footnotesize New England, electrified heating with offshore wind; chronological
record, thirty-nine winters, fifty outage histories each.}
\end{table*}

The coupling, not the fuel limit alone, sets the requirement (Table 5).
With no oil inventory, restoring the standard takes firm capacity of
37\% of mean load when the gas limit follows the load's own weather,
against 13\%--16\% when it is drawn from another winter; with 12 hours
of inventory, the coupled system needs 6 to 10 times as much. Coupling
also roughly doubles the inventory that removes the shortfall: about 2
days against 1 under the central limit, and about 1 week against 3 days
under the stricter one. A fuel limit treated as independent of the
weather, as a capacity-outage table built from historical fuel-related
outage rates treats it, understates both, because the cold that limits
the gas also raises heat-pump load and slows battery recharge. In the
cold spell of late December 2017 and early January 2018, the coldest
5-day period on the record, the oil inventory under the stricter limit
empties on the two coldest days and the battery takes the remaining
deficit in those hours (Fig. 3).

\begin{figure*}[!t]
\centering
\includegraphics[width=\textwidth]{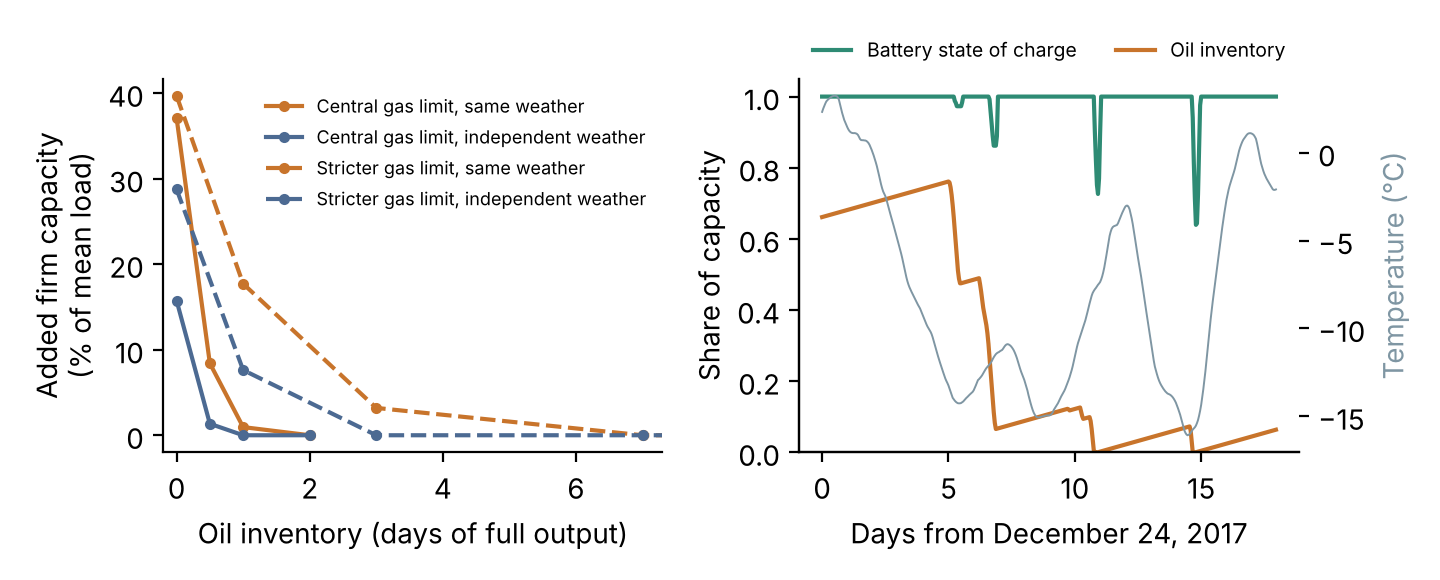}
\caption{Added firm capacity against oil inventory, 8-hour battery, with the gas
limit following the load's weather or drawn from another winter (left);
battery and oil inventory through the December 2017--January 2018 cold
spell, stricter limit and 1 day of inventory, with temperature (right).}
\end{figure*}

Dispatch order matters for the pair as it did for the fleet. Discharging
the battery before burning oil, to conserve fuel, raises the firm
capacity needed by 17\% of mean load at every inventory from 1 to 10
days, because the battery empties in hours the oil units could have
served. The reservoir with fewer hours left at full output should be
held back, as time-to-go dispatch holds back a fleet's short units.
Marginal values follow the same logic: with 1 day of inventory and an
8-hour battery, a gigawatt-hour of oil inventory is worth 0.009 GW of
firm capacity and a gigawatt-hour of battery energy 0.038; with a
16-hour battery, battery energy is worth nothing and oil 0.002 GW per
GWh. Which reservoir carries the marginal value depends on which empties
first in the cold.

\hypertarget{implications}{%
\section*{6. Implications}}

\emph{Fleets by envelope, additions in the actual fleet.} A storage
fleet can be represented by its sustained-power envelope at the
durations of its shortfalls, and by a single reservoir only when its
envelope matches that reservoir's over those durations. Class ratings
for new units should be computed with the existing fleet in place. Both
results assume reliability-oriented dispatch; a fleet dispatched for
arbitrage without a day-ahead forecast of scarcity {[}3, Sec. 5.4{]} may
enter a shortfall in a state closer to proportional dispatch, so the
time-to-go results bound the fleet's contribution from above.

\emph{Coupled reservoirs need the joint weather.} Seasonal storage must
be assessed on a continuous record or from the periodic entry law, and
fuel inventories must be driven by the same temperature that drives the
load and drains the batteries. Treating either reservoir as independent
of the other, or of the year before, understates the energy a system
needs.

The gas limit and refill rate are stylized functions of temperature, and
the results depend on them, as the two limits show; a pipeline-capacity
and gas-demand model would replace them, and electrification would also
reduce gas heating demand. The seasonal case uses one efficiency for
charging and discharging and no separate ratings for electrolysis and
generation.

\hypertarget{conclusion}{%
\section*{7. Conclusion}}

A fleet of storage units reduces to one reservoir only when dispatch
levels the units' remaining hours and the fleet's envelope matches.
Otherwise the fleet must be modeled unit by unit, and credits for new
units computed in the actual fleet. Reservoirs coupled across years or
through a common weather driver need more energy than single-reservoir
conventions report: the season-entry state of seasonal storage and the
common cold that drains batteries and fuel inventories together both
raise the requirement.

\hypertarget{appendix-a.-derivations}{%
\section*{Appendix A. Derivations}}

\hypertarget{a.1-the-envelope-inequality}{%
\subsection*{A.1 The envelope
inequality}\label{a.1-the-envelope-inequality}}

For each unit \(\min(P_i,\bar E_i/t)\le P_i\) and
\(\min(P_i,\bar E_i/t)\le\bar E_i/t\). Summing gives
\(\Pi(t)\le\sum_iP_i\) and \(\Pi(t)\le\sum_i\bar E_i/t\), with equality
only if every unit is power-limited at \(t\) or every unit is
energy-limited at \(t\), which for a mix of durations holds only at or
below the shortest duration or at or above the longest.

\hypertarget{a.2-monotonicity-in-the-initial-state}{%
\subsection*{A.2 Monotonicity in the initial
state}\label{a.2-monotonicity-in-the-initial-state}}

With efficiency \(\eta\) and surplus \(S_t\) available for charging, the
hourly update is the composition of the discharge map
\(x\mapsto x-\min(D_t^+,P,x)\) and the charge map
\(x\mapsto\min(\bar E,x+\eta\min(S_t,P))\), both non-decreasing in
\(x\). Two paths with initial states \(x_0\le x_0'\) therefore satisfy
\(x_t\le x_t'\) for all \(t\). Unserved load \(D_t^+-\min(D_t^+,P,x_t)\)
is non-increasing in \(x_t\), so EENS, loss-of-load hours, and LOLE are
non-increasing in the initial state on every path, and the full-entry
convention gives a lower bound on each.

\hypertarget{a.3-coupled-battery-and-fuel-reservoirs}{%
\subsection*{A.3 Coupled battery and fuel
reservoirs}\label{a.3-coupled-battery-and-fuel-reservoirs}}

Let \(n_t\) be the need left after renewables, firm thermal capacity,
added firm capacity, and pipeline gas, \(C_t^g\) the available capacity
of the dual-fuel units and \(g_t\) the share of it pipeline gas can
provide. The oil inventory \(s_t\in[0,\bar S]\) refills at rate \(\rho\)
and, burned first, delivers \(o_t=\min(n_t^+,(1-g_t)C_t^g,s_t)\); its
regulator rises by \(\Delta L^S_t=\min(n_t^+,(1-g_t)C_t^g)-o_t\), the
oil it fails to deliver when needed. The battery faces
\(d_t=n_t-\min(n_t^+,(1-g_t)C_t^g)+\Delta L^S_t\), and {[}1, Sec. 8.3{]}
gives \(\mathrm{EENS}=\mathbb E\sum_t(d_t-P)^++\mathbb E\,L_0^B(T)\).
The fuel regulator enters the battery's driver, so the two regulators
are nested in series, and they are correlated because \(n_t\), \(g_t\), and the battery's recharge all depend on temperature. Under
battery-first dispatch the order reverses.

\hypertarget{acknowledgment}{%
\section*{Acknowledgment}}

The author used a large language model (Anthropic Claude) to assist with
data processing, simulation code, reformatting to IEEE style, language
editing, and drafting connective and framing text. All technical
results, derivations, and conclusions are the author's own and were
verified by the author.

\hypertarget{data-and-code-availability}{%
\section*{Data and code availability}}

The reanalysis {[}4{]}, {[}5{]}, climate-database {[}6{]}, and energy-drought {[}7{]} data are openly published. The code that
reproduces every number and figure, with its random seeds, accompanies
the paper as supplementary material.

\end{document}